\documentclass{article}

\usepackage[english]{babel}
\usepackage{braket}

\usepackage[a4paper,top=2cm,bottom=2cm,left=3cm,right=3cm,marginparwidth=1.75cm]{geometry}

\usepackage{amsmath}
\usepackage{graphicx}
\usepackage{svg}
\usepackage[colorlinks=true, allcolors=blue]{hyperref}
\usepackage{authblk}
\usepackage{xcolor}
\usepackage{float}

\author[1]{Anna Thorn Ekstrøm\footnote{Email: ate@chem.ku.dk}}
\author[1]{Annika Weisberg Eenholt}
\author[1]{Stephan P. A. Sauer\footnote{Email: sauer@chem.ku.dk}}
\author[3]{Sonia Coriani}
\author[2]{Jacob Kongsted}
\author[2]{Erik Kjellgren}

\affil[1]{\textit{Department of Chemistry, University of Copenhagen, Universitetsparken 5, DK-2100 Copenhagen \O, Denmark.}} \affil[2]{\textit{Department of Physics, Chemistry and Pharmacy,
University of Southern Denmark, Campusvej 55, DK-5230 Odense M, Denmark.}}
\affil[3]{\textit{DTU Chemistry, Technical University of Denmark, Kemitorvet Building 207, DK-2800 Kongens Lyngby, Denmark.}}
\title{Generalized Quantum Linear Response Theory:\\ Theory, Implementation and Application to the UV-Vis Spectra of the Spin-Frustrated Systems H$_3$, H$_5$ and H$_7$}

\begin{document}
\maketitle

\begin{abstract}
We present a generalized quantum linear response framework, using a generalized Hartree-Fock (GHF) based orbital-optimized factorized unitary coupled cluster singles doubles (oo-fUCCSD) ansatz. This allows for a better description of spin-frustrated systems, as it treats both spin-conserving and spin-flipping operators equally.
We have investigated the UV-Vis spectra of the spin-frustrated systems H$_3$, H$_5$ and H$_7$ using both unrestricted linear response theory (uqLR) and generalized linear response theory (gqLR). Both of these are compared to the FCI reference spectrum. 
Moreover, for H$_3$, we have compared the ideal spectrum to real hardware results.
We find that the UV-Vis spectra using gqLR and uqLR are noticeably different, hence they do not predict the same excitation energies or oscillator strengths for most peaks in these spin-frustrated ring systems. 
The gqLR spectra reproduce the FCI spectra more closely than the uqLR spectra for H$_3$ and H$_7$. In particular, gqLR predicts more accurate intensities, whereas uqLR tends to underestimate them. This indicates that gqLR  captures the physics more successfully, making it the preferred choice for spin-frustrated systems. For H$_5$ spectrum, the gqLR does not improve the unrestricted description.
Furthermore, we find that the hardware spectrum of H$_3$ successfully captures some of the main peaks, although the hardware spectrum still deviates from the ideal reference spectrum for both energies and intensities.
We can utilize the spinor structure of the wave function as a building block to expand to two-component or four-component relativistic theory. A consequence of allowing spin mixing is that spin is no longer a well-defined quantum number. However, spin is not a well-defined quantum number in full Dirac theory either, so the problem is unavoidable when moving to a fully relativistic framework. 
\end{abstract}

\section{Introduction}

Accurate prediction of molecular excitation energies is essential for understanding light-matter interactions and photochemistry. Excited-state energies determine the positions featured in UV/Vis absorption spectra, as well as fluorescence and phosphorescence emission profiles. The oscillator strengths govern the intensities. It is therefore crucial to have reliable access to these quantities to describe the molecule of interest in fields spanning from spectroscopy to photochemistry.

\noindent
Response theory is among the most powerful theoretical frameworks for computing excitation energies. It describes how a molecular system responds to external perturbations \cite{olsen1985linear, christiansen1998response, helgaker2012recent}. In quantum chemistry, response theory has long been established as a versatile tool for evaluating electric and magnetic response properties, while simultaneously providing direct access to electronically excited states through solution of the corresponding eigenvalue equations. 

\noindent
Recently, a lot of effort has been directed towards implementing molecular response theory on quantum computers in the form of quantum linear response (qLR) \cite{kim2023two, cai2020quantum, ollitrault2020quantum, ziems2024options, jensen2024quantum, spas229, spas234, spas235, spas238, spas241, spas246, spas249}, since it is believed that this can overcome some of the bottlenecks of linear response calculations on classical computers, e.g., that linear response calculations scale so steeply with system size that they become computationally intractable.

\noindent
date, most qLR formulations employ a reference state based on a restricted Hartree–Fock (RHF) formulation, which imposes spin symmetry on the reference wave function, i.e. forces it to be an eigenfunction of $\hat{S}_z$ and often of $\hat{\bf{S}}^2$. However, choosing a spin restricted wave function minimizes the flexibility in the description of the wave function, which can lead to a poor description of, e.g., spin-frustrated systems \cite{lounis2014non}. 
Spin-frustration is not uncommon among molecules and complexes. It occurs when a spin cannot simultaneously align antiparallel to all of its neighbours. It is especially common in molecules with triangular structure, such as $\text{H}_{3}$ \cite{de2023capturing}, or in metal complexes, $[\text{Cu} (\text{II})_3]\text{M}_3$ \cite{anwar2011spin}, where the spin is preferably non-collinear. In non-collinear systems, the spins are not aligned strictly antiparallel or parallel to one another but point in various directions.
The challenges of spin-frustration are, however, not limited to triangular systems or transition metal complexes. Jiménez-Hoyos et al. demonstrated that for fullerene cages like $\text{C}_{20}$ the generalized Hartree-Fock (GHF) method gave lower energies compared to its restricted counterpart \cite{jimenez2014polyradical}.

\noindent
Unrestricted Hartree–Fock (UHF) relaxes some of the symmetry constraints of RHF but still retains spin-structure limitations, since $\text{S}_z$ is preserved. 
Thus, the non-collinearity of spin-frustrated molecules is not well captured in neither restricted nor unrestricted wave function methods. 
In contrast, GHF removes all spin restrictions and allows for more complicated spin structures \cite{goings2015stability, lowdin1992some, seeger1977self, fukutome1981unrestricted}. Breaking all symmetry constraints gives a more flexible spin orientation, which can lead to lower energies
\cite{lykos1963discussion, lowdin2003fundamental, de2023capturing, luo2011noncollinear}. Furthermore, it results in energetically correct dissociation limits for systems where RHF or UHF poorly describe the dissociation. \cite{jimenez2011generalized, luo2013noncollinear} 

\noindent
In the companion paper about the ground state GHF implementation \cite{GHF2027groundstate}, we have discussed the ground state energies and spin-frustration of the systems H$_3$, H$_5$ and H$_7$. From that study, we can conclude that the systems are non-collinear at the single determinant level using GHF, but collinear using the orbital-optimized factorized unitary coupled cluster singes doubles (oo-fUCCSD) ansatz with a GHF reference for the chosen active spaces.

\noindent
Generalized wave functions are important to efficiently describe spin-frustrated systems. Allowing the reference state to break spin symmetry also gives rise to a broader class of electronic excitations that are not allowed in restricted nor unrestricted qLR theory. 
For mean-field generalized wave functions, excited states methods such as two-component configuration interaction singles (2cCIS), two-component linear response time-dependent Hartree-Fock theory (LR-TD2cHF) or two-component time-dependent density functional theory (TDDFT) have already been investigated \cite{Yamaki2000-tu, goings2015approximate,kuhn2013implementation}.
Recently, complex-valued unitary coupled cluster with an equation-of-motion treatment of excited states has been applied to molecules in strong magnetic fields \cite{grazioli2025unitary}.

\noindent
In this paper, we present a quantum linear response theory for a multi-reference wave function based on a generalized Hartree-Fock formulation, i.e., the derivation and implementation of generalized quantum linear response theory (gqLR).
While restricted quantum linear response theory are already well established in NISQ computers (Ziems et al. \cite{ziems2024options} and Jensen et al. \cite{jensen2024quantum}), to our knowledge, no effort has been put towards deriving and implementing a generalized quantum linear response. 
In order to obtain gqLR, we build on the already existing framework of Ziems et al. and Jensen et al.
Using generalized wave functions, we impose no spin-symmetry restrictions in the wave function optimization nor in the response framework. The wave function employed is thus a GHF-based oo-fUCCSD wave function, i.e., an orbital-optimized factorized unitary coupled cluster with singles and doubles wave function built on a generalized Hartree-Fock reference. 

\noindent
The manuscript is organized as follows: In Section~\ref{Theory} we present the theory behind the generalized oo-fUCCSD ansatz and the gqLR equations. Section~\ref{CompDet} summarizes the computational details and discusses error mitigation techniques. In Section~\ref{Results} we apply the theory to the spin-frustrated systems H$_3$, H$_5$ and H$_7$, and we compare uqLR and gqLR to the FCI reference spectrum for these spin-frustrated systems. Additionally, we discuss the real hardware spectrum H$_3$ in comparison to the ideal spectrum.
Finally, Section~\ref{Conclusion} provides concluding remarks.

\section{Theory}\label{Theory}

In this section we present the generalized orbital-optimized unitary coupled cluster ansatz and the generalized quantum linear response equations. Throughout this work we use indices $P$, $Q$, $R$, $S$, $T$, $U$, $M$, $N$ for spin-orbitals.

\subsubsection*{The Generalized Unitary Coupled Cluster Ansatz}

In order to introduce the orbital optimized unitary coupled cluster (oo-UCC) ansatz, we start by introducing the active space approximation \cite{roos1980complete, siegbahn1980comparison, siegbahn1981complete}. The oo-UCC method is the quantum analogue to the classical multi-configurational self-consistent field (MCSCF) approach \cite{hinze1967multi, adams1967orbital}. Both methods split the orbitals into smaller subspaces denoted inactive ($I$), active ($A$) and virtual ($V$). Applying this approximation, the total wave function, $\ket{0(\boldsymbol{\theta})}$, can be written as
\begin{eqnarray}
    \ket{0(\boldsymbol{\theta})}=\ket{I} \otimes \ket{A(\boldsymbol{\theta})}\otimes \ket{V} 
\end{eqnarray}
where $\boldsymbol{\theta}$ is the vector of the, in general, complex amplitudes in the parametrization of the active space. We can generate the active part of the multi-configurational wave function by applying a unitary transformation, $U(\theta)$, to the active part of the reference wave function $\ket{A}$,
\begin{eqnarray}
    \ket{A(\boldsymbol{\theta})} = U(\theta)\ket{A}.
\end{eqnarray}
Similarly, the operators can be decomposed into subspaces
\begin{eqnarray}
    \hat{O}=\hat{O}_I \otimes \hat{O}_A \otimes \hat{O}_V,
\end{eqnarray}
implying that an expectation value can be calculated as a product of expectation values for the three subspaces,
\begin{eqnarray}
    \bra{0(\boldsymbol{\theta})}\hat{
O}\ket{0(\boldsymbol{\theta})}=\bra{I}\hat{O}_I\ket{I} \cdot \bra{A(\boldsymbol{\theta})}\hat{O}_A \ket{A(\boldsymbol{\theta})} \cdot \bra{V} \hat{O}_V\ket{V}.
\end{eqnarray}
The expectation values over the inactive and virtual spaces are normally handled classically, as they are not computationally demanding, whereas the expectation value in the active space is evaluated using quantum resources.

\noindent
A widely used ansatz in quantum computing applications for quantum chemistry is the unitary coupled cluster ansatz \cite{bartlett1989alternative, anand2022quantum, evangelista2019exact,romero2019strategies}
\begin{eqnarray}
    \ket{\text{UCC}(\boldsymbol{\theta})} = \mathrm{e}^{\sum_i \left \{\hat{T}_i(\theta_i)-\hat{T}_i^\dagger(\theta_i)\right \}}\ket{{\text{GHF}}},
\end{eqnarray}
which is constructed by applying an exponentiated sum of anti-Hermitian excitation operators, i.e., a unitary operator, to a reference state - usually the Hartree-Fock state. 
In the case of a generalized wave function one must use the GHF ansatz as reference state.
For unitary coupled cluster singles doubles (UCCSD) we truncate the sum of cluster operators after the double excitations, which implies that the operators $\hat{T}_i(\theta_i)$ will be single excitation operators,
\begin{eqnarray}
&&\hat{T}_{A_IA_A}(\theta)=\theta_{A_I}^{A_A} \hat{a}_{A_A}^\dagger \hat{a}_{A_I}
\end{eqnarray}
and double excitation operators
\begin{eqnarray}
&&\hat{T}_{A_IA_JA_AA_B}(\theta)=\theta_{A_IA_J}^{A_AA_B}\hat{a}_{A_A}^\dagger \hat{a}_{A_B}^\dagger \hat{a}_{A_J} \hat{a}_{A_I},
\end{eqnarray}
where $\hat{a}_{A_A}^\dagger$ and $\hat{a}_{A_I}$ are the creation and annihilation operators with respect to the spin-orbitals in the active space, and the amplitudes, $\theta$, are complex numbers. The indices $A_I$ and $A_J$ denote the active space spin-orbitals that are occupied in the reference wave function, while $A_A$ and $A_B$ denote the active space spin-orbitals that are unoccupied in the reference wave function.

\noindent
The oo-UCC state, \cite{mizukami2020orbital,sokolov_quantum_2020}
\begin{eqnarray}
    \ket{\text{oo-UCC}(\boldsymbol{\theta},\boldsymbol{\kappa})} = \mathrm{e}^{-\hat{\kappa}(\boldsymbol{\kappa})}\mathrm{e}^{\sum_i\left(\hat{T}_i(\theta_i)-\hat{T}^\dagger_i(\theta_i)\right)}\ket{{\text{GHF}}},
\end{eqnarray}
is then obtained by additionally applying to the UCC ansatz the 
generalized orbital rotation operator, $\hat{\kappa}(\boldsymbol{\kappa})$, defined as
\begin{eqnarray}
    \hat{\kappa}(\boldsymbol{\kappa})=\sum_{PQ}\kappa_{PQ}\hat{a}^\dagger_P \hat{a}_Q \qquad PQ \in \{IA, IV, AA, AV, AI, VI, VA  \},
\end{eqnarray}
where $\kappa_{PQ}$ is the complex orbital rotation coefficient and the sums run over all spin-orbitals. 
However, only non-redundant orbital rotations are included, which are the inactive to active ($IA$), inactive to virtual ($IV$), active to active ($AA$) and active to virtual ($AV$) rotations. 

\noindent
In order to make a coupled cluster wave function feasible on a quantum computer, it must be written as a product of excitation operators. This is called factorized orbital-optimized unitary coupled cluster (oo-fUCC) 
\begin{eqnarray}
    \ket{\text{oo-fUCC}(\boldsymbol{\theta},\boldsymbol{\kappa})} = \mathrm{e}^{-\hat{\kappa}(\boldsymbol{\kappa})}\prod_i\mathrm{e}^{\hat{T}_i(\theta_i)-\hat{T}_i^\dagger(\theta_i)}\ket{{\text{GHF}}}.
\end{eqnarray}
We can thus define the generalized oo-fUCCSD wave function as 
\begin{eqnarray}
    \ket{\text{oo-fUCCSD}(\boldsymbol{\theta},\boldsymbol{\kappa})} = \mathrm{e}^{-\hat{\kappa}(\boldsymbol{\kappa})}  \mathrm{e}^{\hat{T}_2(\theta_2)-\hat{T}_2^\dagger(\theta_2)}\mathrm{e}^{\hat{T}_1(\theta_1)-\hat{T}_1^\dagger(\theta_1)}\ket{{\text{GHF}}}.
\end{eqnarray}
However, instead of letting the orbital rotation operators, $\mathrm{e}^{-\hat{\kappa}(\boldsymbol{\kappa})}$, act on the states, it is advantageous to let them act on the Hamiltonian, leading to the rotated Hamiltonian,
\begin{eqnarray}
    \hat{\Tilde{H}}(\boldsymbol{\kappa})=\mathrm{e}^{\hat{\kappa}(\boldsymbol{\kappa})}\hat{H}\mathrm{e}^{-\hat{\kappa}(\boldsymbol{\kappa})},
\end{eqnarray}
where $\hat{H}$ is the Hamiltonian in second quantization,
\begin{eqnarray}\label{eq: Hamiltonian}
    \hat{H}=\sum_{PQ} h_{PQ} \hat{a}_P^\dagger \hat{a}_Q + \frac{1}{2} \sum_{PQRS} g_{PQRS} \hat{a}_P^\dagger \hat{a}_R^\dagger \hat{a}_S \hat{a}_Q.
\end{eqnarray} 
The optimal values of the orbital rotation coefficients and the amplitudes are then found by minimizing the energy with respect to the wave function parameters, $\boldsymbol{\kappa}$ and $\boldsymbol{\theta}$, 
\begin{eqnarray}
    \min_{\boldsymbol{\kappa}, \boldsymbol{\theta}} E_\text{gs}=\min_{\boldsymbol{\kappa}, \boldsymbol{\theta}} \bra{\text{UCC}(\boldsymbol{\theta})}\hat{\Tilde{H}}(\boldsymbol{\kappa})\ket{\text{UCC}(\boldsymbol{\theta})}.
\end{eqnarray}
This is done using the orbital-optimized variational quantum eigensolver (oo-VQE) \cite{mizukami2020orbital, sokolov_quantum_2020}, where the orbital rotations ($\boldsymbol{\kappa}$) are handled classically and the circuit parameters ($\boldsymbol{\theta}$) are evaluated on quantum hardware.

\subsubsection*{Generalized Quantum Linear Response Theory}

Starting from the work of Ziems et al. \cite{ziems2024options} and Jensen et al. \cite{jensen2024quantum} on quantum linear response (qLR) theory or quantum equation-of-motion (qEOM), we need to extend it from a restricted wave function to the generalized wave function. The existing quantum linear response is based on classical MCSCF, where the response operators preserve spin symmetries. 
When lifting all restrictions on the response operators, we obtain a generalized quantum linear response (gqLR) theory.
The first order linear response equation for MCSCF yields \cite{olsen1985linear, helgaker2012recent}
\begin{eqnarray}
   \boldsymbol{\beta}(\omega) = (\mathbf{E}^{[2]} - \omega \mathbf{S}^{[2]})^{-1}\boldsymbol{V}^{\omega,[1]},
\end{eqnarray}
where $\boldsymbol{\beta}(\omega)$ denotes the response vector, which can be grouped into an excitation and a deexcitation part \begin{eqnarray}
    \boldsymbol{\beta}(\omega) = \begin{pmatrix}
        \boldsymbol{Z}(\omega) \\ \boldsymbol{Y}^*(\omega)
    \end{pmatrix},
\end{eqnarray}
$\mathbf{E}^{[2]}$ denotes the Hessian matrix, $\mathbf{S}^{[2]}$ denotes the metric matrix and $\boldsymbol{V}^{\omega,[1]}$ denotes the property gradient vector. If the property gradient vector, $\boldsymbol{V}^{\omega,[1]}$, is zero, we can rewrite the equation to an eigenvalue problem with the excitation energies, $\omega$, as the eigenvalues,
\begin{eqnarray}\label{eq: eigenvalue_eq}
\mathbf{E}^{[2]}\boldsymbol{\beta}(\omega)=\omega \mathbf{S}^{[2]}\boldsymbol{\beta}(\omega).
\end{eqnarray}
The electronic Hessian consists of submatrices, $\mathbf{A}$ and $\mathbf{B}$, 
\begin{eqnarray}
    \mathbf{E}^{[2]} = \begin{pmatrix} \mathbf{A} & \mathbf{B} \\ \mathbf{B}^* & \mathbf{A}^* \end{pmatrix}.
\end{eqnarray}
Each element of the submatrices can be defined as
\begin{eqnarray}
    \mathbf{A} = \begin{pmatrix} \mathbf{A}^{qq} & \mathbf{A}^{qG} \\ 
    \mathbf{A}^{Gq} & \mathbf{A}^{GG} \end{pmatrix}
    =
    \begin{pmatrix}
        \bra{0}[\hat{q}_\mu^\dagger, \hat{H}, \hat{q}_{\mu'}]\ket{0} & 
        \bra{0}[\hat{q}_\mu^\dagger, \hat{H}, \hat{G}_{n'}]\ket{0} \\
        \bra{0}[\hat{G}_n^\dagger, \hat{H}, \hat{q}_{\mu'}]\ket{0} & 
        \bra{0}[\hat{G}_n^\dagger, \hat{H}, \hat{G}_{n'}]\ket{0}
    \end{pmatrix}
\end{eqnarray}
\begin{eqnarray}
    \mathbf{B} = \begin{pmatrix} \mathbf{B}^{qq} & \mathbf{B}^{qG} \\ 
    \mathbf{B}^{Gq} & \mathbf{B}^{GG} \end{pmatrix}
    =
    \begin{pmatrix}
        \bra{0}[\hat{q}_\mu^\dagger, \hat{H}, \hat{q}_{\mu'}^\dagger]\ket{0} & 
        \bra{0}[\hat{q}_\mu^\dagger, \hat{H}, \hat{G}_{n'}^\dagger]\ket{0} \\
        \bra{0}[\hat{G}_n^\dagger, \hat{H}, \hat{q}_{\mu'}^\dagger]\ket{0} & 
        \bra{0}[\hat{G}_n^\dagger, \hat{H}, \hat{G}_{n'}^\dagger]\ket{0}
    \end{pmatrix},
\end{eqnarray}
where each block element is given by the symmetrized double commutator
\begin{eqnarray}
    [\hat{O}, \hat{H}, \hat{O}'] = \frac{1}{2}\left([\hat{O}, [\hat{H}, \hat{O}']] 
    + [\hat{O}', [\hat{H}, \hat{O}]]\right).
\end{eqnarray}
The metric is defined as
\begin{eqnarray}
    \mathbf{S}^{[2]}=\begin{pmatrix}
        \boldsymbol{\Sigma} & \boldsymbol{0}\\ \boldsymbol{0} & -\boldsymbol{\Sigma}^*
    \end{pmatrix}
\end{eqnarray}
where the respective matrices are
\begin{eqnarray}
    \boldsymbol{\Sigma}=\begin{pmatrix}
        \bra{0}[\hat{q}_{\mu}^\dagger,\hat{q}_{\mu'}]\ket{0} & \bra{0}[\hat{q}_{\mu}^\dagger,\hat{G}_{n'}]\ket{0} \\ \bra{0}[\hat{G}_n^\dagger,\hat{q}_{\mu'}]\ket{0} & \bra{0}[\hat{G}_{n}^\dagger,\hat{G}_{n'}]\ket{0}
    \end{pmatrix}.
\end{eqnarray}

\noindent
For the sake of clarity we have removed the wave function's dependence on $\boldsymbol{\theta}$ in the equations. 

\noindent
The orbital rotation operator, $\hat{q}_\mu$, works between the different subspaces, whereas the excitation operator, $\hat{G_n}$, works within the active space. Using the naive operator formalism from Ziems et al. \cite{ziems2024options}, we can extend the operators to the generalized framework. In order to do so, we must use the most general expressions for the operators, namely,
\begin{eqnarray}\label{eq: naive_gen_orbital_rot}
    \hat{q}_{PQ}= \hat{a}_P^\dagger \hat{a}_Q
\end{eqnarray}
as the naive generalized orbital rotation operator that works between the spaces. The naive generalized active space single and double excitation operators read,
\begin{equation}\label{eq: naive_gen_active_space}
\begin{split}
    &\hat{G}_{A_A A_I} = \hat{a}_{A_A}^\dagger \hat{a}_{A_I} \\    &\hat{G}_{A_A A_I A_B A_J}= \hat{a}_{A_A}^\dagger \hat{a}_{A_B}^\dagger \hat{a}_{A_J} \hat{a}_{A_I}.
\end{split}
\end{equation}
In linear response with singles and doubles excitations all unique single and double excitations are included. In generalized linear response, we also include cross operators, i.e. operators that are absent in the unrestricted formalism, as they connect the $\alpha$ and $\beta$ orbitals. Cross operators are included in the orbital rotations, $\hat{q}_{PQ}$, and the single excitations, $\hat{G}_{A_A A_I}$, but are omitted in the double excitations since $\hat{G}_{A_A A_I A_B A_J}=-\hat{G}_{A_B A_I A_A A_J}=\hat{G}_{A_A A_J A_B A_I}$. Thus, only the unique double excitations with $A_A > A_B$ and $A_I > A_J$ are included.

\noindent
The $A^{qq}, B^{qq}$ and $\Sigma^{qq}$ 
terms are computed through reduced density matrices.
To derive the orbital term from the Hessian we start by writing out the symmetrized double commutator
\begin{eqnarray}
[\hat{q}^\dagger_\mu,\hat{H},\hat{q}_{\mu'}] = \frac{1}{2} \left([\hat{q}_\mu^\dagger,[\hat{H},\hat{q}_{\mu'}]]+[\hat{q}_{\mu'},[\hat{H},\hat{q}_\mu^\dagger]]\right).
\end{eqnarray}
Using the Jacobi identity to the second term yields
\begin{eqnarray}
    [\hat{q}_{\mu'},[\hat{H},\hat{q}_\mu^\dagger]] = -[\hat{H},[\hat{q}_\mu^\dagger,\hat{q}_{\mu'}]] + [\hat{q}_\mu^\dagger,[\hat{H},\hat{q}_{\mu'}]].
\end{eqnarray}
Since $[\hat{q}_\mu^\dagger, \hat{q}_{\mu'}]$ is simply a sum of two excitation operators, the first term on the right hand side thus reduces to a commutator between the Hamiltonian and the sum of two excitation operators. The expectation value of this commutator corresponds to the orbital rotation gradient, which is zero, since our wave function is variationally optimized.
By flipping the inner commutator of the second term we arrive at
\begin{eqnarray}
    [\hat{q}^\dagger_\mu, \hat{H}, \hat{q}_{\mu'}] &=& \frac{1}{2}\left([\hat{q}_\mu^\dagger,[\hat{H},\hat{q}_{\mu'}]] + [\hat{q}_\mu^\dagger,[\hat{H},\hat{q}_{\mu'}]]\right) \nonumber \\
    &=& [\hat{q}_\mu^\dagger,[\hat{H},\hat{q}_{\mu'}]].
\end{eqnarray}
The orbital Hessian term is calculated as this double commutator. For our hardware calculations the Hessian is forced to be Hermitian, since the noise from the quantum computer can break the stationary condition.
\newline
We derive the expression for a generic matrix element from which both the $A^{qq}_{\mu\mu'}$ and $B^{qq}_{\mu\mu'}$ elements can be computed by substituting the adjoint operator according to the term one wishes to compute,
\begin{eqnarray}
    \langle 0 | [\hat{q}_\mu, \hat{H}, \hat{q}_{\mu'}]|0\rangle,
\end{eqnarray}
where $\hat{q}_\mu = \hat{q}_{TU}$ and $\hat{q}_{\mu'} = \hat{q}_{MN}$.
The double commutator is expanded to
\begin{eqnarray}
     \langle 0 |\hat{q}_{TU}\hat{H} \hat{q}_{MN}|0\rangle -  \langle 0 |\hat{q}_{TU}\hat{q}_{MN}\hat{H}|0\rangle- \langle 0 |\hat{H}\hat{q}_{MN}\hat{q}_{TU}|0\rangle +  \langle 0 |\hat{q}_{MN}\hat{H}\hat{q}_{TU}|0\rangle.
\end{eqnarray}
For simplicity, the derivation has been divided into two parts the one-electron part of the Hamiltonian and the two-electron part of the Hamiltonian. 
We define the 1-RDM and 2-RDM  as
\begin{eqnarray}
    D_{PQ} = \langle 0 | \hat{a}_P^\dagger \hat{a}_Q | 0 \rangle, \qquad d_{PQRS} = \langle 0 | \hat{a}_P^\dagger \hat{a}_R^\dagger \hat{a}_S \hat{a}_Q | 0 \rangle,
\end{eqnarray}
respectively. The 2-RDMs obey the symmetry relations (Eq. 1.7.21 in \cite{helgaker2000molecular}) $
    d_{PQRS} = -d_{RQPS} = -d_{PSRQ} = d_{RSPQ}.$
The one electron part of the Hessian element reads,
\begin{equation}
\begin{aligned}
\langle0|[\hat{q}_{TU}, \hat{H}^{1e}, \hat{q}_{MN}]|0\rangle \\
   = \sum_{PQ} \left \{ h_{PQ} \Bigl( \right . 
   & \delta_{MQ}\delta_{PU}D_{TN} - \delta_{PU}d_{TNMQ} - \delta_{QM}d_{TNPU} + \delta_{UM}d_{TNPQ}
    - \langle 0 | \hat{a}_T^\dagger \hat{a}_P^\dagger \hat{a}_M^\dagger \hat{a}_U \hat{a}_Q \hat{a}_N | 0 \rangle 
    \\
    - & \delta_{UM}\delta_{NP}D_{TQ} + \delta_{UM}d_{TQPN} + \delta_{NP}d_{TQMU} - \delta_{UP}d_{TQMN}
    + \langle 0 | \hat{a}_T^\dagger \hat{a}_M^\dagger \hat{a}_P^\dagger \hat{a}_U \hat{a}_N \hat{a}_Q | 0 \rangle \\
    - & \delta_{QM}\delta_{NT}D_{PU} + \delta_{NT}d_{PUMQ} + \delta_{QM}d_{PUTN} - \delta_{QT}d_{PUMN}
    + \langle 0 | \hat{a}_P^\dagger \hat{a}_M^\dagger \hat{a}_T^\dagger \hat{a}_Q \hat{a}_N \hat{a}_U | 0 \rangle \\
    + & \left .
    \delta_{NP}\delta_{QT}D_{MU} - \delta_{QT}d_{MUPN} - \delta_{NP}d_{MUTQ} + \delta_{NT}d_{MUPQ}
    - \langle 0 | \hat{a}_M^\dagger \hat{a}_P^\dagger \hat{a}_T^\dagger \hat{a}_N \hat{a}_Q \hat{a}_U | 0 \rangle \Bigr) \right \},
\end{aligned}
\end{equation}
which reduces to the following 1-electron components
\begin{equation}
         \langle0|[\hat{q}_{TU}, \hat{H}^{1e}, \hat{q}_{MN}]|0\rangle = \sum_{PQ}h_{PQ} \Bigl( \delta_{MQ}\delta_{PU}D_{TN} - \delta_{UM}\delta_{NP}D_{TQ} - \delta_{QM}\delta_{NT}D_{PU} + \delta_{NP}\delta_{QT}D_{MU} \Bigr),
\end{equation}
when utilizing the symmetry relations of the 2-RDMs, and realizing that the 3-RDMs cancel out.
After contracting the indices $P$ and $Q$ with the Kronecker deltas, the final simplified expression is
\begin{equation}
     \langle0|[\hat{q}_{TU}, \hat{H}^{1e}, \hat{q}_{MN}]|0\rangle=\sum_{P} \left(- \delta_{UM}h_{NP}D_{TN} - h_{PM}\delta_{NT}D_{PU}\right)+ h_{UM}D_{TN} + h_{NT}D_{MU}.
\end{equation}
Similarly, the two-electron part can be evaluated and the final expression reads,
\begin{eqnarray}
 \lefteqn{
 \langle0|[\hat{q}_{TU}, \hat{H}^{2e}, \hat{q}_{MN}]|0\rangle}\\
=\frac{1}{2}\sum_{PQR}
\!\!\!\!\!\!&&\!\!\!\!
(g_{UMPQ}\,d_{TNPQ}
- g_{PMUQ}\,d_{TNPQ}
- g_{UPQM}\,d_{TNQP}
+ g_{PQUM}\,d_{TNPQ}
\nonumber \\ &&
- g_{NPQR}\,d_{TPQR}\,\delta_{UM}
+ g_{NPUQ}\,d_{TPMQ}
+ g_{PQNR}\,d_{TQPR}\delta_{UM}
- g_{UPNQ}d_{TPMQ}
\nonumber \\ &&
- g_{PMQR}\,d_{PUQR}\,\delta_{NT}
+ g_{PMQT}\,d_{PUQN}
+ g_{PQRM}\,d_{PURQ}\,\delta_{NT}
- g_{PTQM}\,d_{PUQN}
\nonumber \\ &&
+ g_{NTPQ}\,d_{MUPQ}
- g_{NPQT}\,d_{MUQP}
- g_{PTNQ}\,d_{MUPQ}
+ g_{PQNT}\,d_{MUPQ}).
\end{eqnarray}
The elements of the metric are derived from the expression
\begin{eqnarray}
    \langle 0|[\hat{q}_{TU}^\dagger, \hat{q}_{MN}]|0\rangle = \langle 0 | \hat{a}_U^\dagger \hat{a}_T \hat{a}_M^\dagger \hat{a}_N - \hat{a}_M^\dagger \hat{a}_N \hat{a}_U^\dagger \hat{a}_T | 0 \rangle =D_{UN} \delta_{TM}- D_{MT} \delta_{UN}.
\end{eqnarray}
The rest of the terms from the matrices contain higher order reduced density matrices, and are computed as expectation values.

\noindent
The excitation energies, $\omega$, obtained from Eq. \eqref{eq: eigenvalue_eq}, are used to compute the oscillator strength of a transition. For the $k$-th state the oscillator strength is computed as described in \cite{ziems2024options},
\begin{equation}\label{eq: oscillator_strength}
    f_{k} = \frac{2}{3}\,\omega_{k} \sum_\gamma| \braket{0|[\hat{\mu}_\gamma, \hat{\tilde{O}}_k]|0} |^2,
\end{equation}
where $\hat{\mu}_\gamma$ is the electric dipole operator with $\gamma \in \{x,y,z\}$. $\hat{\tilde{O}}_k$ is the normalized excitation operator defined as
\begin{eqnarray}
    \hat{\tilde{O}}_k=\frac{\hat{O}_k}{\sqrt{\braket{k|k}}}=\frac{\hat{O}_k}{\sqrt{\braket{0|[\hat{O}_k, \hat{O}_k^\dagger]|0}}},
\end{eqnarray}
with
\begin{eqnarray}
    \hat{O}_k=\sum_{l\in \mu,n}(Z_{k,l}\hat{X}_l^\dagger + Y_{k,l}^*\hat{X}_l).
\end{eqnarray}
$\hat{X}_l$ consists of the orbital rotation operators and the active space single double excitation operators, which for the generalized case are defined in equations \eqref{eq: naive_gen_orbital_rot} and \eqref{eq: naive_gen_active_space}.

\section{Computational Details}\label{CompDet}

We have chosen the molecules H$_3$, H$_5$ and H$_7$ for computing vertical excitation energies with the new generalized linear response formalism. All of these molecules are modelled by a ring structure, hence they exhibit spin-frustration, and are therefore prime examples for illustrating the advantages of the generalized linear response formalism. 
The geometry for the hydrogen rings are such that each hydrogen nucleus is separated by 1 Å distance from its neighbours, as it was done for similar hydrogen rings by Goings et al. \cite{goings2015stability}. 

\noindent
The computations are carried out using the 6-31G basis set \cite{ditchfield1971self, hehre1972self} for H$_5$ and H$_7$ and the larger def2-SVP basis set \cite{weigend2005balanced} for H$_3$. 
All calculations have been carried out in the active space approximation, and the active spaces are denoted (\#electrons, \#spin-orbitals). 
The active spaces are (3,6), (5,10) and (7,14) for H$_3$, H$_5$ and H$_7$, respectively. All electrons are included in the active space, hence they only differ from FCI in the number of virtual orbitals. The FCI space for the molecules would be (3,30), (5,20) and (7,28), respectively. 
The generalized Hartree-Fock orbitals, and the Hamiltonian's one- and two-electron integrals are obtained from PySCF \cite{sun2020recent, https://doi.org/10.1002/jcc.23981, https://doi.org/10.1002/wcms.1340}. The GHF orbitals are reoptimized and used as starting point in the oo-fUCCSD wave function optimizations. Both the GHF reoptimization and the oo-fUCCSD optimization were performed using the generalized orbitals branch of the SlowQuant program \cite{slowquant}. The uqLR calculations are carried out on the unrestricted orbitals branch of SlowQuant \cite{volsgaard_inprep}. The energy convergence criterion for both programs is set to $10^{-10}$ Hartree for the energy and $10^{-8}$ for the gradient. The details of the wave function optimization and the calculations of the ground state energies are discussed elsewhere \cite{GHF2027groundstate}. The FCI spectrum is obtained through exact diagonalization using the FCI solver form PySCF for H$_7$ and SlowQuant for H$_3$ and H$_5$. For the empirical broadening of the spectra we use Gaussian functions with a full width at half maximum (FWHM) 0.3 eV. 
The classical generalized linear response is calculated using SlowQuant. The calculations using simulated and real quantum hardware use SlowQuant's Qiskit \cite{javadi2024quantum} interface, from which we can compute the quantum generalized linear response.
We are applying ansatz-based read-out
and gate error mitigation strategy (M0) from Ziems et al. \cite{ziems2025understanding} and post-selection as error mitigation tools to improve the hardware results. In the M0 approach, the confusion matrix, $\boldsymbol{M}_0$, is computed by executing the ansatz with all parameters set to 0 for each basis state. This captures the read-out and part of the gate errors, which is inverted and applied to the bit-string probability vector, $\boldsymbol{p}_\text{mitigated}=\boldsymbol{M}_0^{-1}\boldsymbol{p}_\text{raw}$.
Post-selection is a straightforward error-mitigation protocol for measurements executed in the computational ($Z$) basis.
For generalized wave functions the number of $\alpha$ electrons and the number of $\beta$ electrons are not conserved quantities, but only the total number of electrons. The post-selection was applied to Pauli strings in the computational basis to filter out measurements that did not conserve the total number of electrons.
The different error mitigation techniques are tested in the infinite shot limit on the Fake Torino machine on IBM to eliminate the statistical errors. 
The hardware results are run on the IBM Aachen machine with 15000 shots. The number of retained shots after post-selection is 6550. The circuits were transpiled with optimization level 3, using the
Jordan-Wigner transformation \cite{jordan1928paulische} and qubit-wise commutativity for
measurement grouping \cite{verteletskyi2020measurement, gokhale2020n}. The 
circuit depth is 1074 and contains 1554 one-qubit and 480 two-qubit gates.

\section{Results and Discussion}\label{Results}

We have simulated UV-Vis spectra for H$_3$, H$_5$ and H$_7$ using the ideal statevector backend. One additional spectrum for H$_3$ was also computed on real quantum hardware.
In the following section we will compare unrestricted qLR (uqLR) \cite{volsgaard_inprep} and gqLR to an FCI reference spectrum. Furthermore, we will discuss the limits encountered in the quantum hardware calculation.

\subsection*{Comparison of gqLR and uqLR}

\begin{figure}[H]
 \centering
 \includegraphics[width=15cm]{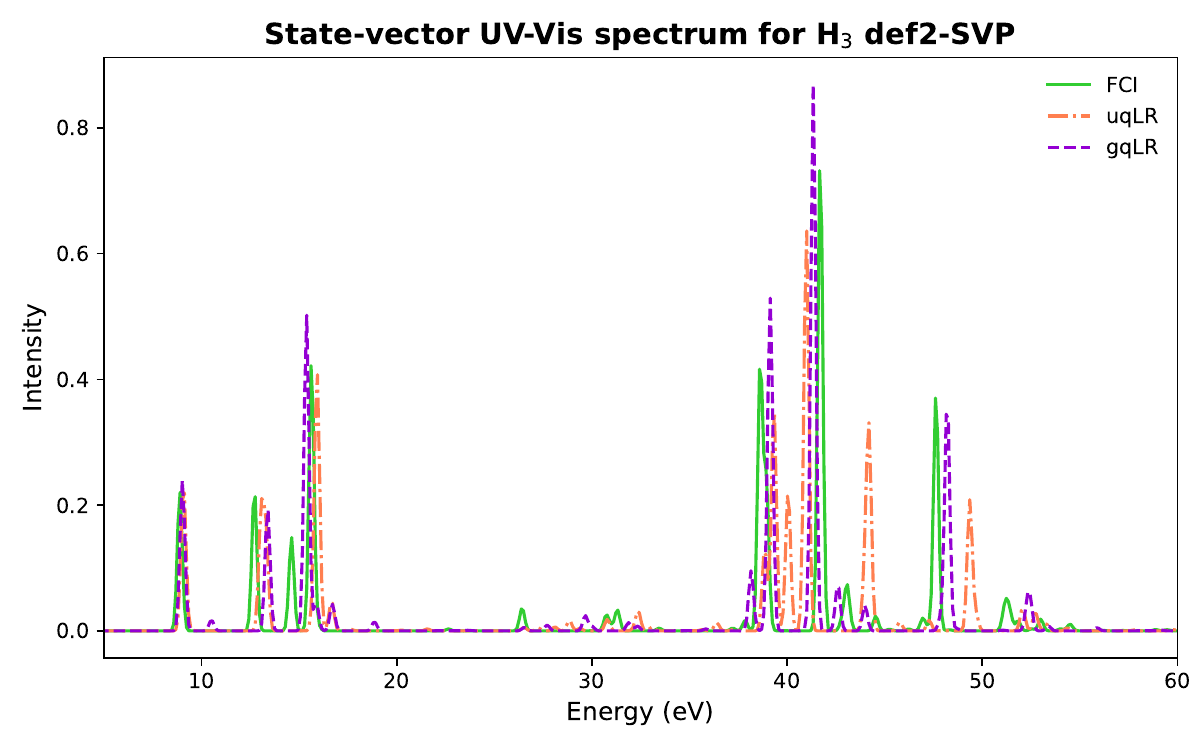}
 \caption{The state-vector simulated UV-Vis spectrum for H$_3$ using the def2-SVP basis set. The active space is (3,6).}
    \label{fig: H3_ULR+GLR}
\end{figure}

We have computed the FCI, gqLR, and uqLR UV-Vis spectra for all molecules. The choice between uqLR and gqLR leads to fundamental and structural differences in the spectra. To determine which method is more accurate, we compare both to the FCI reference spectrum. 
We expect the gqLR reference to give a better description of the molecules than uqLR, since the gqLR allows for cross operators in both the wave function optimization and in the linear response. These cross operators are omitted in uqLR. In contrast, gqLR includes all excitations simultaneously. oo-fUCCSD ground state energy calculations for all molecules confirm that the generalized oo-fUCCSD finds a lower energy minimum compared to the unrestricted oo-fUCCSD.
The FCI spectrum, uqLR, and gqLR for H$_3$ are presented in Figure \eqref{fig: H3_ULR+GLR}. Both methods, uqLR and gqLR, predict a slight red-shift of the dominant peak around 42 eV. gqLR overestimates the intensity whereas uqLR underestimates the intensity. The peak around 8 eV demonstrates good agreement across all three spectra, both regarding the position and the intensity. In the 12 -- 16 eV region FCI features three peaks. Both methods capture the first and the last peak, but neither predict the middle peak. In the regions from 38 -- 41 eV and 44 -- 50 eV uqLR predicts peaks that deviate substantially from the FCI spectrum.
The gqLR spectrum resembles the FCI spectrum more closely, especially regarding the position, for almost all peaks in these regions. Overall, gqLR overestimates the intensity for the more intense peaks relative to FCI, but reproduces both the position and intensities considerably better than uqLR. uqLR performs poorly, especially by predicting peaks that are far from the peaks in the FCI spectrum, and underestimating intensities for the prominent peaks. This indicates that gqLR is better suited to describe the physics of the H$_3$ molecule.

\begin{figure}[H]
 \centering
 \includegraphics[width=15cm]{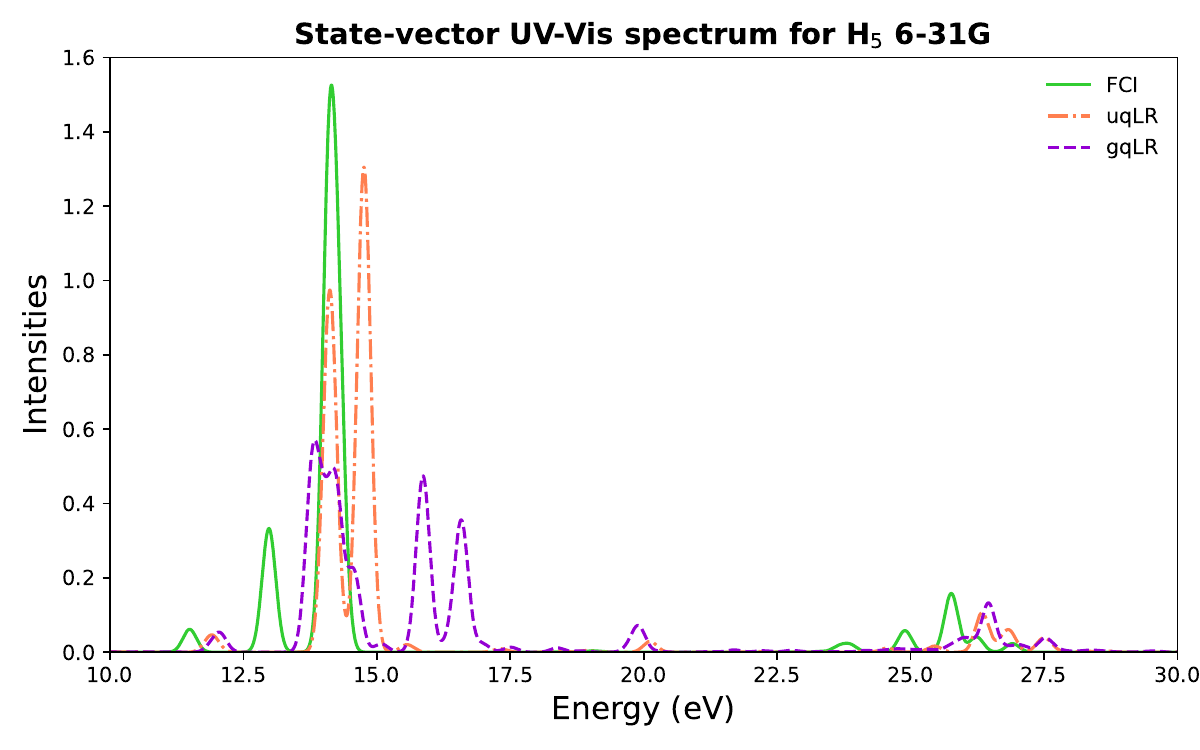}
 \caption{The state-vector simulated UV-Vis spectrum for H$_5$ using the 6-31G basis set. The active space is (5,10).}
    \label{fig: H5}
\end{figure}

\begin{figure}[H]
 \centering
 \includegraphics[width=15cm]{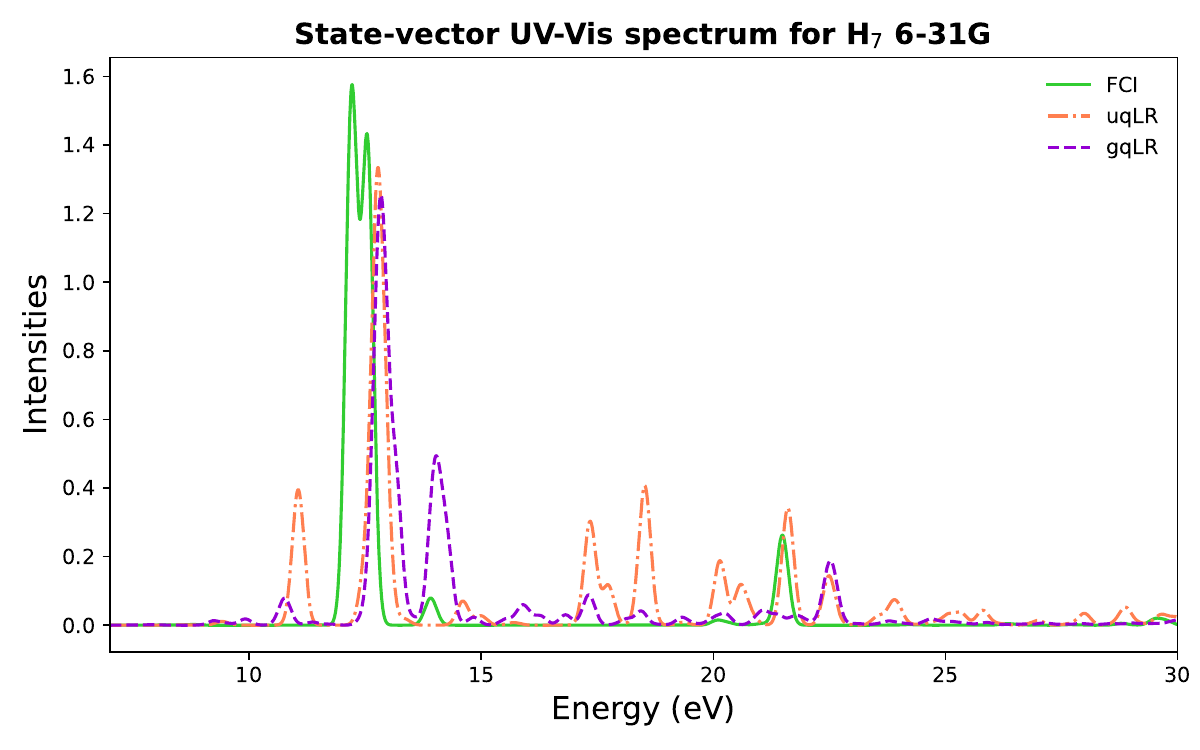}
 \caption{The state-vector simulated UV-Vis spectrum for H$_7$ using the 6-31G basis set. The active space is (7,14).}
    \label{fig: H7}
\end{figure}

\noindent
The spectra for H$_5$ and H$_7$ are presented in Figure \eqref{fig: H5} and Figure \eqref{fig: H7}. 
Figure \eqref{fig: H5} shows that gqLR and uqLR agree less with FCI for H$_5$ than for the H$_3$ case. One possible explanation for this is, that compared to H$_3$, more higher excitations are neglected as the wave function and the linear response only include single and double excitations.
Neither gqLR nor uqLR fully reproduce the FCI spectrum. Both methods predict the position of the high-intensity peak in the FCI spectrum, but underestimate the intensity. The high-intensity peak consists of two close-lying transitions that through broadening appear as one peak. For gqLR we suspect that the peak is split into weaker peaks, which gives the additional peak at around 16 -- 17 eV, that is not present in FCI. In the region from 11.8 to 17.5 eV, the total intensities have been calculated, and yield 2.27 for the FCI, 2.36 for gqLR and 2.36 for uqLR. Hence, in this region the total oscillator strengths are comparable, even though the intensities for gqLR are distributed over several transitions. The generalized description does not give a clear improvement over the unrestricted description for the spectrum of H$_5$, and both methods have proven to have similar oscillator strength to FCI in the dominant region.

\noindent
The UV-Vis spectrum for H$_7$ is presented in Figure \eqref{fig: H7}. Similar to the H$_5$ spectrum, the FCI spectrum of H$_7$ is dominated by one high-intensity peak around 12.5 eV. Neither method reproduces the position or the intensity of this peak. gqLR has a high-intensity peak slightly blue-shifted, and an additional peak around 14.5 eV, where FCI does not predict any peaks. As for H$_5$, we attribute this to the FCI peak being split into several weaker peaks in gqLR. The total oscillator strength for FCI, uqLR and gqLR in the 10 -- 15 eV region is 3.00, 2.17 and 2.71, respectively. For gqLR this is a 10\% underestimation of the total intensity, whereas uqLR underestimates the intensity by 28\%. In the 15 -- 20 eV region, where the FCI spectrum shows no transitions, both methods predict low-intensity peaks, most pronounced for the uqLR. Finally, the weak FCI peak at 22 eV is reproduced by the uqLR, but is absent in the gqLR. Neither method fully reproduces the full FCI spectrum of H$_7$ regarding positions or intensities. However, gqLR reproduces the intensity of the dominant FCI peak considerably better than uqLR.

\noindent
Based on the comparison of gqLR and uqLR with FCI we can conclude that for H$_3$ and H$_7$ the gqLR method better reproduces the FCI spectrum compared to uqLR. This demonstrates the importance of treating spin-frustrated systems through a generalized framework when using the active-space approximation. For H$_5$ the advantage of gqLR over uqLR is less evident. 

\subsection*{Comparison of Cross Operators in the Optimization vs. the Linear Response}

\begin{figure}[H]
 \centering
 \includegraphics[width=15cm]{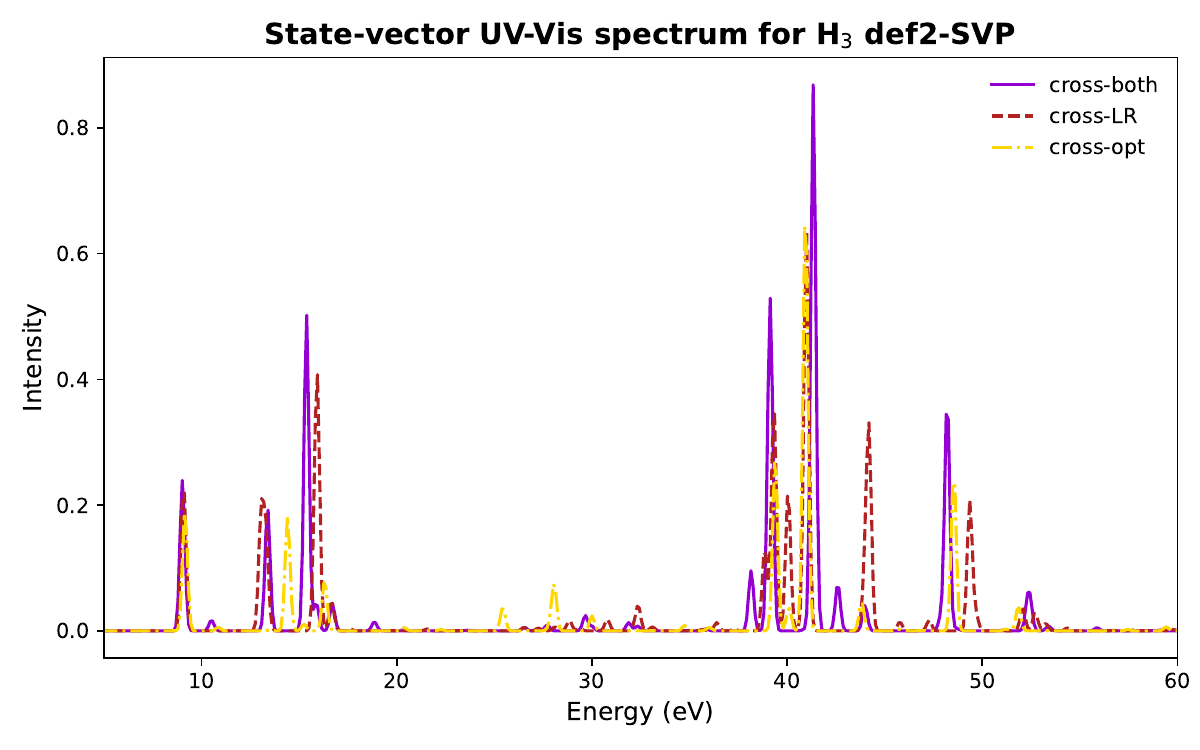}
 \caption{The state-vector simulated UV-Vis spectrum for H$_3$ using the def2-SVP basis set. The active space is (3,6). For the cross-LR we have only included the cross operators in the linear response calculation. In the cross-opt we have only included cross operators in the wave function optimization.}
    \label{fig: H3_spin-flip_analysis}
\end{figure}

The gqLR and the uqLR differ in both the operators that are allowed in the optimization of the ground state and the allowed response operators. gqLR has cross operators in both the optimization and the linear response part, whereas unrestricted does not include cross operators. 
Figure \eqref{fig: H3_spin-flip_analysis} shows the UV-Vis spectrum for H$_3$ when the cross operators are only included in the optimization part (cross-opt), when the cross operators are only included in the linear response part (cross-LR) and when the cross operators are present in both (cross-both). The reference orbitals are obtained from PySCF UHF for both cross-opt and cross-LR.
This is done in order to determine, whether the spectral differences arise from the generalized reference, the inclusion of cross response operators, or both. 

\noindent
The Figure demonstrates that among the methods the cross-LR spectrum exhibits the closest agreement to the cross-both spectrum for most peaks. However, it also predicts peaks far from the cross-both spectrum.
Since the cross-LR calculation does not include cross operators in the optimization, and we start from the UHF orbitals, the ground state energy converges to the unrestricted ground state energy. The optimized orbitals are separated into $\alpha$ and $\beta$ orbitals, and thus removing the cross operators from the response corresponds to removing the spin-flipping states, which already have no intensity. Therefore, this gives the uqLR spectrum. 
When the cross operators are only included in the optimization, the energy converges to the generalized ground state energy. However, like orbitals in general, the generalized orbitals are not unique. The combination of $\alpha$ and $\beta$ can differ from run to run without changing the energy. Since the part of the response space removed by the cross operators is determined from the orbitals, the spectrum can change slightly from run to run.
Even though the cross-LR spectrum more closely resembles the cross-both spectrum compared to the cross-opt spectrum, the agreement is still not satisfactory. Consequently, the cross operators must be included in both the optimization and the linear response to obtain an accurate cross-both spectrum of H$_3$.
When starting from the unrestricted orbitals, including the cross operators in the response only gives the unrestricted spectrum. An improvement over the unrestricted spectrum requires a more generalized wave function, which can be obtained by starting from the GHF orbitals, which mix the $\alpha$ and $\beta$ orbitals or by including the cross operators in the optimization. However, if the cross operators are included in the optimization, they must then also be included in the response. Otherwise, the response lacks part of the operator space used to describe the wave function. Therefore, it is essential to include the cross operators in both. 

\subsection*{H$_3$ Hardware Spectrum}

\begin{figure}[H]
 \centering
 \includegraphics[width=15cm]{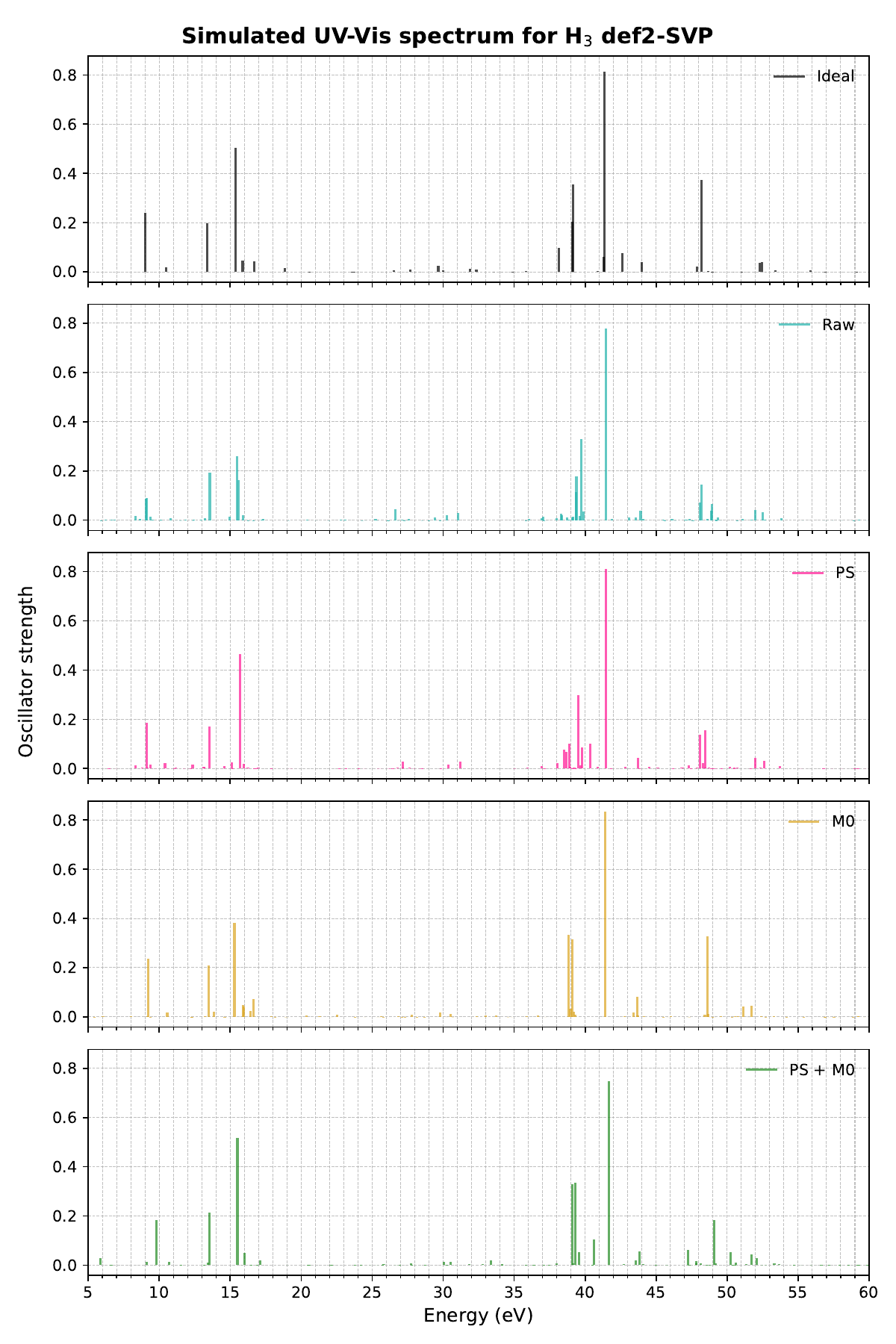}
 \caption{The FakeTorino simulated UV-Vis spectrum for H$_3$ using the def2-SVP basis set. The active space is (3,6). This includes both ideal, raw, M0, post-selected (PS) and M0+PS results.}
    \label{fig: H3 all_mit}
\end{figure}

We have tested different error mitigation techniques in order to obtain the best results for the H$_3$ hardware spectrum. To isolate the effect of hardware noise, simulations were performed with a noise model derived from the FakeTorino backend in Qiskit in the infinite-shot limit, thereby eliminating statistical (shot) errors. The results are shown in Figure \eqref{fig: H3 all_mit}. The ideal spectrum is obtained from a noiseless simulation, while the raw result is obtained from a noisy simulation using the noise model derived from IBM’s FakeTorino backend, without any error mitigation. The post-selected (PS) and M0 results are obtained by applying PS or M0, respectively, and the PS + M0 result by applying both.
Comparing the ideal, raw and PS spectra (panels 1,2 and 3, respectively) shows that the PS spectrum resembles the ideal spectrum more closely than the raw spectrum does. Especially the intensities in the low energy region at 8 -- 16 eV and the high-intensity peak at 42 eV are improved. PS does not improve the peak around 48 eV compared to the raw result. Overall, we expect PS to improve the results obtained on the QPU. Panel 4 likewise shows a clear improvement when M0 is applied compared to the raw results. Here the intensities are generally closer to those of the ideal spectrum, and the peak around 48 eV is better described. Hence, M0 is also expected to improve the hardware results. In panel 5, both error mitigation techniques are applied. Combining them appears to improve the results slightly in some regions than either technique alone. The intensity at the peak around 14 eV and the position of the peak around 39 eV are improved. In contrast, for the high-intensity peak at 42 eV the PS+M0 performs considerably worse than the other methods.

\begin{figure}[H]
 \centering
 \includegraphics[width=15cm]{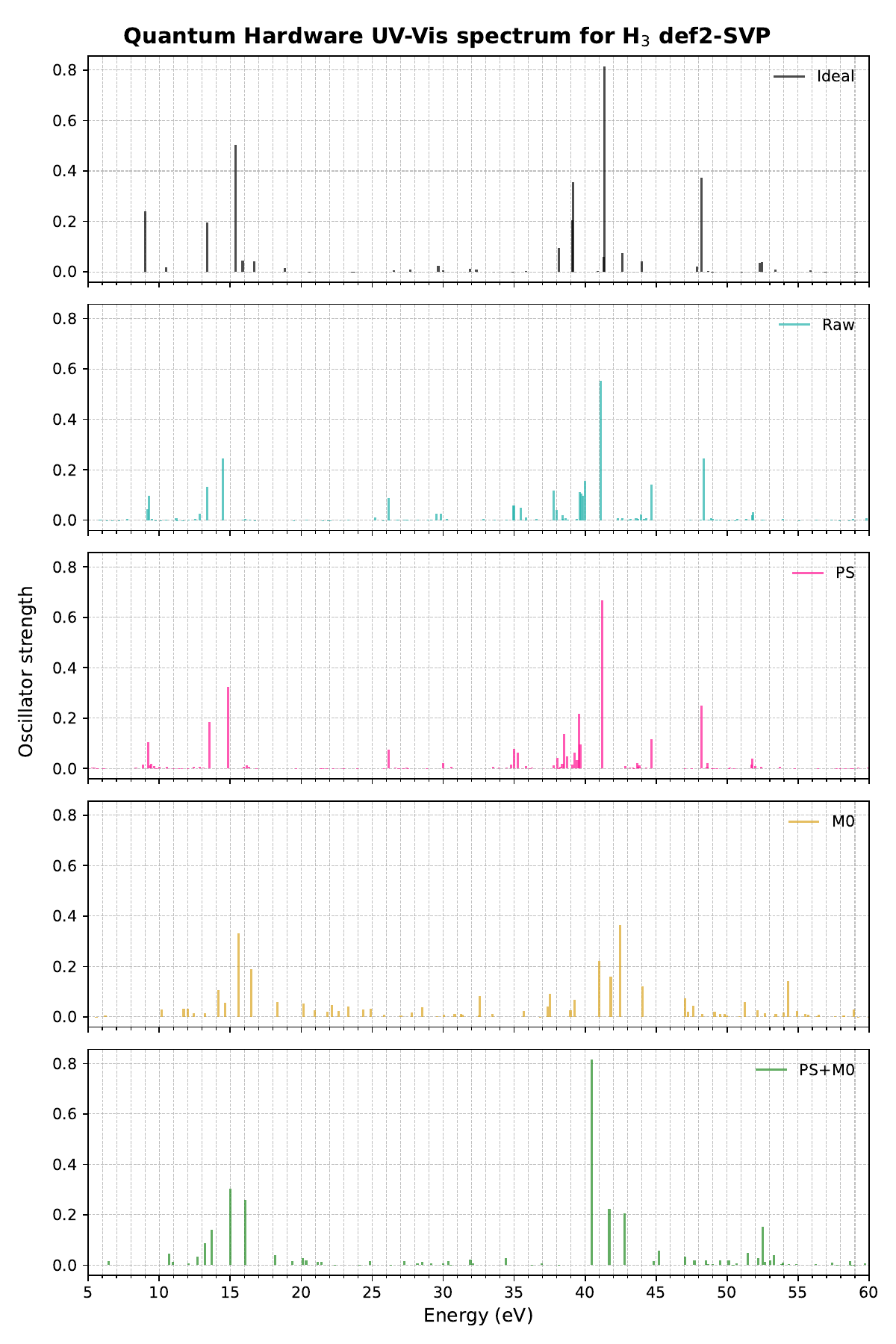}
 \caption{The QPU (IBM Aachen) UV-Vis spectrum for H$_3$ using the def2-SVP basis set. The active space is (3,6). This includes raw results, post-selected (PS) results, M0 results, and PS+M0 results.}
    \label{fig: H3 all}
\end{figure}

\noindent
The UV-Vis spectrum for the hardware calculation of H$_3$, using the different error mitigations, is shown in Figure \eqref{fig: H3 all}. These spectra differ from what we expected based on the analysis of the simulated spectra. For the simulated spectra, both M0 and M0+PS improved regions of the results compared to the raw result, however, for the hardware result applying M0 or M0+PS (panels 4 and 5) does not appear to be beneficial. The M0 and M0+PS error mitigated spectra bear little resemblance to the ideal spectrum, as all intensities are underestimated and the position of almost all peaks is shifted. We relate this problem to the length of the circuit and the large amounts of CNOT gates (480) that introduce noise. The calculation took 76 minutes of QPU time. As the quantum computer changes its noise profile over time (noise drift), the validity of M0's noise characterisation diminishes, further falsely correcting the spectrum \cite{rasmussen2026tiledM0}. The tendency we saw for M0+PS in the simulated spectrum is also in huge contrast to the hardware result where the combined error mitigation yields results with little resemblance to the ideal spectrum.
Post-selection (panel 3) shows similar trends for the simulated and hardware results. As seen in Figure \eqref{fig: H3 all} applying the PS in most cases both yields more accurate intensities and shifts the excitation energies closer to those of the ideal spectrum, however it is evident that the intensity remains noticeably underestimated. 

\begin{figure}[H]
 \centering
 \includegraphics[width=15cm]{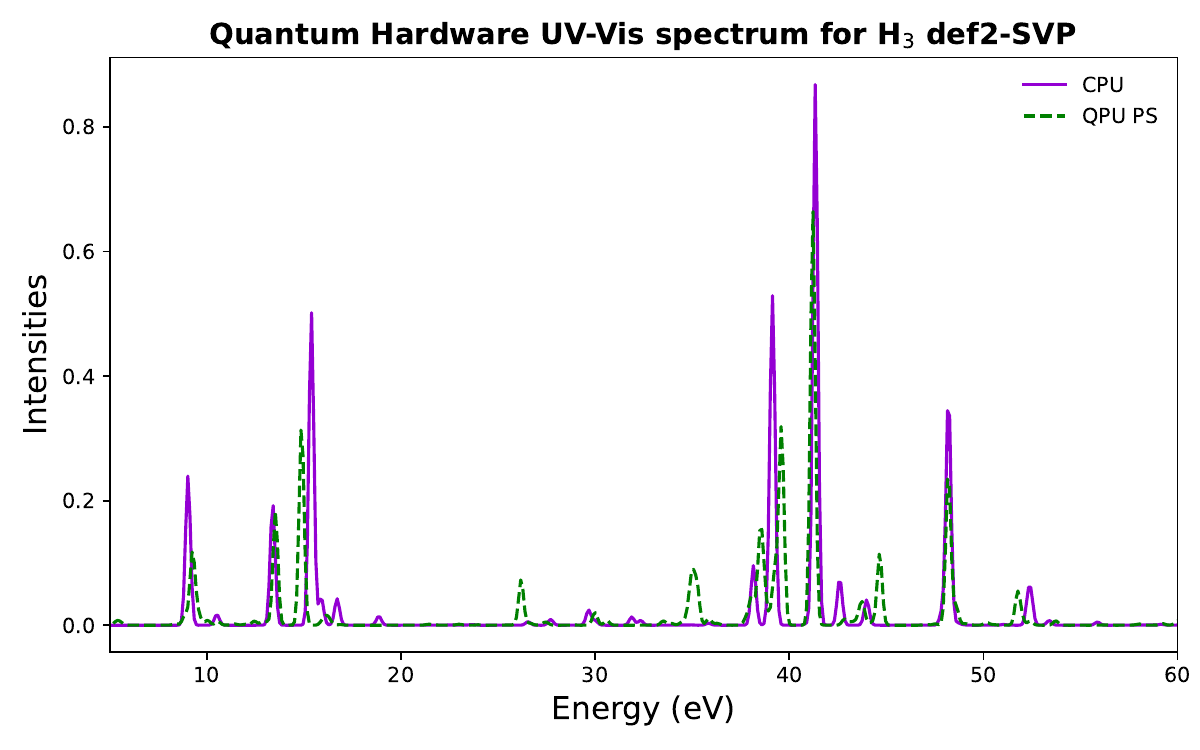}
 \caption{The QPU (IBM Aachen) UV-Vis spectrum for H$_3$ using the def2-SVP basis set. The active space is (3,6).}
    \label{fig: H3}
\end{figure}

\noindent
Figure \eqref{fig: H3} presents only the hardware PS result and the ideal results. We see peaks in the regions from 5--20 eV and from 35--55 eV for both the CPU and the QPU calculations.
When comparing the CPU and QPU hardware results, it becomes clear that the QPU successfully captures some of the prominent peaks observed in the CPU result, while missing several important peaks. 

\section{Conclusion}\label{Conclusion}

We presented a new generalized linear response framework to accurately handle spin-frustrated systems. The generalized linear response theory does not obey the same symmetry constraints as restricted or unrestricted linear response, hence cross excitations are allowed in generalized linear response. Consequently, this enables an accurate treatment of spin-frustrated systems. UV-Vis spectra have been simulated for H$_3$, H$_5$ and H$_7$ using the ideal statevector backend, and additionally one hardware spectrum for H$_3$ has been computed. 

\noindent
We have compared gqLR and uqLR to FCI. This indicates that the gqLR spectrum restores the FCI spectrum more closely and gqLR especially outperforms uqLR for H$_3$ and H$_7$. For H$_3$ both positions and intensities are better captured, whereas for H$_7$ gqLR predicts more accurate peak intensities. For H$_5$, we found no advantage of using gqLR over uqLR. 
We attribute the spectral differences between uqLR and gqLR to the cross operators, which are omitted in the uqLR. To determine whether these differences arise from the cross operators in the wave function or in the linear response of gqLR, we performed calculations that include the cross operators in only one of the two. The analysis suggests that the cross operators matter in both the wave function optimization and the linear response.
Furthermore, the QPU spectrum reproduces some of the peaks of the CPU spectrum, however, we still see discrepancies, which we assign to the noise introduced by the large number of CNOT gates. Different error mitigation techniques have been tested, but only post-selection (PS) improved the final results over the raw results. The use of M0 systematically degraded the spectrum. In other words, the hardware result demonstrates that within the scope of these hardware-based calculations, solely applying PS yields the spectrum most resembling the reference.  
This newly presented generalized linear response can be used to efficiently describe spin-frustrated systems and we expect it to be able to handle complex parameters of the wave function that can occur when applying magnetic fields or using a relativistic wave function.

\section*{Acknowledgements}
The authors are grateful to Pernille Volsgaard Christensen for making her uqLR branch of SlowQuant available for us prior to publication. We are also grateful for fruitful discussions with Karl Michael Ziems about the hardware calculations.
Financial support from the Novo Nordisk Foundation (NNF) for the focused research project ``Hybrid Quantum Chemistry on Hybrid Quantum Computers (HQC)$^2$'' (NNF Grant No. NNFSA220080996) is acknowledged. 
A.T.E acknowledges the support by Danish Data Science Academy, which is funded by the Novo Nordisk Foundation (NNF21SA0069429) and VILLUM FONDEN (40516) and A.W.E.  acknowledges financial support in the form of a PhD scholarship from The Danish Quantum Algorithm Academy (DQAA).

\pagebreak

\bibliographystyle{unsrt} 
\bibliography{sample}      
\end{document}